\documentclass[12pt]{article}
\usepackage{amsmath,amsthm,booktabs,array,longtable,enumitem,microtype,needspace}
\usepackage[T1]{fontenc}
\usepackage[utf8]{inputenc}
\usepackage{lmodern,amssymb}
\usepackage[a4paper,margin=23mm]{geometry}
\usepackage{xcolor,slashed}
\usepackage[colorlinks=true,linkcolor=blue!50!black,citecolor=blue!50!black,urlcolor=blue!50!black,
  bookmarksopen=true,pdfstartview=FitH,
  pdftitle={From CFT to the Standard Model}]{hyperref}
\setlist{itemsep=3pt,topsep=2pt}

\newtheorem{theorem}{Theorem}
\newtheorem{proposition}[theorem]{Proposition}
\newtheorem{lemma}[theorem]{Lemma}
\newtheorem{corollary}[theorem]{Corollary}
\newtheorem{conjecture}[theorem]{Conjecture}
\theoremstyle{definition}
\newtheorem{definition}[theorem]{Definition}
\newtheorem{remark}[theorem]{Remark}
\newcommand{\SU}{\mathrm{SU}}\newcommand{\U}{\mathrm{U}}
\newcommand{\CC}{\mathbb{C}}\newcommand{\ZZ}{\mathbb{Z}}\newcommand{\RR}{\mathbb{R}}

\newcommand{\su}{\mathfrak{su}}\newcommand{\uu}{\mathfrak{u}}
\newcommand{\tb}{\bar 3}
\newcommand{\Ht}{\widetilde H}
\DeclareMathOperator{\Tr}{Tr}
\newcommand{\Spin}{\mathrm{Spin}}
\newcolumntype{L}[1]{>{\raggedright\arraybackslash}p{#1}}
\newcommand{\Lag}{\mathcal L}
\title{From CFT to the Standard Model}
\author{Albert Schwarz}
\begin{document}
\maketitle
\begin{abstract}
In this paper, we prove that the Standard Model and its modification with massive neutrinos can be regarded as a minimal renormalizable quantization of a classical conformal theory. This CFT can be obtained 
from the exceptional Jordan algebra, as was shown in a companion paper, but we do not use the notion of Jordan algebra in the present paper. We discuss OPE's in CFT and the Standard Model and the application of L-functionals to the Standard Model. We describe the asymptotic observables of the classical conformal theory and discuss the asymptotic observables of the Standard Model.
\end{abstract}

\section{Introduction}

The tree action of the Standard Model contains only one parameter with a dimension, the mass parameter of the Higgs field. (If right-handed neutrinos are included, there is also their mass matrix.) Without these parameters the action is conformally invariant. In the present paper we go in the opposite direction: we start with a classical conformal field theory (CFT) and show that the Standard Model is its minimal renormalizable quantization.

The classical theory is a gauge theory with the group $\SU(3)\times\U(2)$. It is described in Section~\ref{sec:classical}. It is the most general theory without dimensional parameters for the given fields, and it is free of anomalies. In Section~\ref{sec:q} we consider its quantization. A renormalizable quantization must contain all gauge-invariant terms of dimension at most four, and the only terms of this kind that are absent from the conformal theory are the mass terms. In this way we obtain the Standard Model, and the Standard Model with massive neutrinos if right-handed neutrinos are present (Section~\ref{sec:sm}). Quantization preserves gauge invariance and violates conformal invariance. In Section~\ref{sec:ope} we compare the operator product expansions in the conformal theory and in the quantized theory. In Section~\ref{sec:L} we introduce the notion of L-functional, using the BRST formalism, and notice that the equations of this formalism and the evolution operator have a limit as $\hbar$ tends to zero. In Section~\ref{sec:asym} we construct asymptotic observables of the classical conformal theory and discuss the asymptotic observables of the Standard Model.

It is shown in \cite{I} that the conformal theory considered here can be obtained from an embedding of $\SU(3)\times\U(2)$ into the structure group of the exceptional Jordan algebra (Albert algebra). The present paper does not use Jordan algebras and can be read independently of \cite{I}.

\section{The classical theory}\label{sec:classical}

\subsection{Group and fields}

The gauge group is $G=\SU(3)\times\U(2)$. Let $R=\CC^3$ and $D=\CC^2$ be the defining representations of its two factors, and let $\det$ be the determinant of the $\U(2)$ factor. The fields are the gauge fields $G_\mu,W_\mu,B_\mu$ of $\SU(3)$, $\SU(2)$ and $\U(1)$, left-handed Weyl fermions, each in three copies (generations), and one complex scalar $H$.
\begin{center}
\small
\begin{tabular}{@{}lllcr@{}}
\toprule
Field & Representation of $G$ & Meaning & $(\SU(3),\SU(2))$ & $Y$\\
\midrule
$Q$ & $R\otimes D$ & left-handed quarks & $(3,2)$ & $1/6$\\
$u^c$ & $R^*\otimes\det^{-2}$ & conjugate of $u_R$ & $(\tb,1)$ & $-2/3$\\
$d^c$ & $R^*\otimes\det$ & conjugate of $d_R$ & $(\tb,1)$ & $1/3$\\
$L$ & $D\otimes\det^{-2}$ & left-handed leptons & $(1,2)$ & $-1/2$\\
$e^c$ & $\det^3$ & conjugate of $e_R$ & $(1,1)$ & $1$\\
$\nu^c$ (optional) & trivial & conjugate of $\nu_R$ & $(1,1)$ & $0$\\
\midrule
$H$ & $D\otimes\det$ & scalar & $(1,2)$ & $1/2$\\
\bottomrule
\end{tabular}
\end{center}
The scalar matrix $z\in\U(2)$ acts by $z^{6Y}$. We put $\Ht=i\sigma_2\bar H$, which has $Y=-\frac12$. The elements $(\omega,\omega^{-1})$ with $\omega^3=1$ act trivially on all fields. So the group acting faithfully is $G/\ZZ_3$.

\subsection{The action}

Use the signature $(+,-,-,-)$ and
\[
D_\mu=\partial_\mu-ig_3G^a_\mu T^a-ig_2W^j_\mu T^j-ig_YB_\mu Y .
\]
The Lagrangian of the conformal theory is
\begin{equation}\label{L0}
\begin{aligned}
\Lag_0={}&-\tfrac14\big(G_{\mu\nu}^2+W_{\mu\nu}^2+B_{\mu\nu}^2\big)+\sum_\psi i\bar\psi\bar\sigma^\mu D_\mu\psi+(D_\mu H)^\dagger D^\mu H-\lambda(H^\dagger H)^2\\
&-\big(Q\,Y_u\,u^cH+Q\,Y_d\,d^c\Ht+L\,Y_e\,e^c\Ht+L\,Y_\nu\,\nu^cH+\mathrm{h.c.}\big).
\end{aligned}
\end{equation}
Here $Y_u,Y_d,Y_e,Y_\nu$ are complex $3\times3$ matrices in generation space, and the color, weak and spinor indices are contracted in the only invariant way. The term with $Y_\nu$ is present only if $\nu^c$ is. The parameters are
\begin{equation}\label{couplings}
c=(g_3,g_2,g_Y,\lambda,Y_u,Y_d,Y_e,Y_\nu),
\end{equation}
all dimensionless. There are no mass terms.

\begin{lemma}\label{lem:terms}
Up to total derivatives, topological terms and constants, every real local gauge-invariant and Poincar\'e-invariant term of dimension at most four is a linear combination of
\begin{itemize}
\item the kinetic terms (with arbitrary Hermitian matrices in generation space for the fermions), $(H^\dagger H)^2$, and the Yukawa terms in \eqref{L0};
\item $H^\dagger H$;
\item $\nu^c\nu^c$ and its conjugate, if $\nu^c$ is present.
\end{itemize}
\end{lemma}
\begin{proof}
\emph{Scalars.} $\SU(2)$ acts transitively on the unit sphere in $D$. So invariant polynomials in $H,\bar H$ are polynomials in $H^\dagger H$. With two derivatives only the kinetic term remains after integration by parts.

\emph{Two fermions.} A mass term pairs two left-handed fields. The pair must be invariant under $G$. Comparing colors and hypercharges in the table, only $\nu^c\nu^c$ is possible. With one derivative the pair is $\bar\psi D\psi$ with both fields of the same type.

\emph{Two fermions and a scalar.} One fermion is a weak doublet and the other a weak singlet. Color leaves $Qu^c$, $Qd^c$, $Le^c$ and $L\nu^c$, with hypercharges $-\frac12,\frac12,\frac12,-\frac12$. This determines whether $H$ or $\Ht$ occurs. The invariant is unique in each case.

\emph{Gauge fields.} Two curvatures give the kinetic terms and topological terms. A curvature with two fermions has dimension five. Four fermions have dimension six.
\end{proof}

\subsection{Conformal invariance}

\begin{theorem}
The action $S_0=\int\Lag_0\,d^4x$ is invariant under conformal transformations of Minkowski space.
\end{theorem}
\begin{proof}
On a space with metric $g$ replace the scalar operator $-D^2$ by the conformal Laplacian $P_g=-D^2+\frac16R$ (in Euclidean conventions). For $\hat g=e^{2\sigma}g$ and a fixed connection one has
\[
P_{\hat g}(e^{-\sigma}H)=e^{-3\sigma}P_gH,\qquad \slashed D_{\hat g}(e^{-3\sigma/2}\psi)=e^{-5\sigma/2}\slashed D_g\psi .
\]
So the kinetic terms of $H$ and $\psi$ are invariant if $H\to e^{-\sigma}H$ and $\psi\to e^{-3\sigma/2}\psi$. The Yang--Mills term is invariant in dimension four. The Yukawa terms have weight $-(\frac32+\frac32+1)=-4$ and the quartic term has weight $-4$, which cancels the weight $4$ of the volume element. For a conformal transformation of flat space, combine the diffeomorphism with the rescaling that restores the metric. The special conformal transformations are not defined everywhere in Minkowski space; for them the invariance is understood locally (for fields with support in a domain where the transformation is regular) or infinitesimally.
\end{proof}

Equivalently, on the field equations the improved stress tensor is traceless:
\begin{equation}\label{stress}
\Theta_{\mu\nu}=T_{\mu\nu}-\tfrac13\big(\partial_\mu\partial_\nu-\eta_{\mu\nu}\partial^2\big)H^\dagger H,\qquad \Theta^\mu{}_\mu=0 .
\end{equation}
By Lemma~\ref{lem:terms}, $S_0$ is \emph{the most general} classical action without dimensional parameters for these fields, after normalization of the kinetic terms (which are assumed to be positive definite).

\subsection{Anomalies}

\begin{proposition}
All gauge anomalies and the mixed gravitational anomaly cancel in each generation.
\end{proposition}
\begin{proof}
With $q=6Y$, the $\SU(3)^3$ anomaly is $2-1-1=0$. The mixed anomalies are
\[
\SU(3)^2\U(1):\ 2-4+2=0,\qquad \SU(2)^2\U(1):\ 3\cdot1-3=0,
\]
and the traces of $q$ and $q^3$ are
\[
6-12+6-6+6=0,\qquad 6-192+24-54+216=0 .
\]
The number of weak doublets is $3+1=4$, so there is no Witten anomaly. The field $\nu^c$ contributes nothing. There are no other global anomalies: for the group $G=\SU(3)\times\U(2)$ and for $G/\ZZ_3$ the bordism group $\Omega^{\Spin}_5(BG)$ is trivial \cite{DGL}.
\end{proof}

Therefore the theory can be quantized without additional fields.

\section{Quantization}\label{sec:q}

\subsection{The quantized theory}

A renormalizable quantization must include all invariant terms of dimension at most four, because in general such terms are needed as counterterms, or are allowed as finite renormalizations. By Lemma~\ref{lem:terms}, the only terms that are absent from \eqref{L0} are the mass terms. So the quantized theory has the Lagrangian
\begin{equation}\label{Lq}
\boxed{\;\Lag=\Lag_0+t\,H^\dagger H-\big(\tfrac12\,\nu^cM\nu^c+\mathrm{h.c.}\big),\;}
\end{equation}
where $t$ is a real number of dimension $(\text{mass})^2$ and $M$ is a complex symmetric $3\times3$ matrix of dimension mass. The last term is present only with $\nu^c$.

\begin{theorem}\label{thm:quant}
Consider perturbation theory in the couplings $c$ with a gauge-invariant renormalization.
\begin{enumerate}
\item The family of theories \eqref{Lq} is renormalizable to all orders: the counterterms are of the form \eqref{Lq}, up to redefinitions of the fields.
\item Two renormalizations of the same theory differ by a formal change of the parameters $c,t,M$, up to field redefinitions and constants.
\item Without $\nu^c$, the parameters that appear in quantization and not in the classical conformal theory reduce to one real number $t$. With $\nu^c$ they are $t$ and $M$.
\end{enumerate}
\end{theorem}
\begin{proof}
We rely on two published theorems.

\emph{Step 1: existence.} Since the one-loop anomalies cancel, there is a subtraction scheme in which the gauge identities (Slavnov--Taylor identities) hold to all orders. This is the Adler--Bardeen theorem, proved by Anselmi \cite{Anselmi} for power-counting renormalizable gauge theories coupled to matter.

\emph{Step 2: the freedom.} Suppose that two such schemes agree up to order $\hbar^{k-1}$. At order $\hbar^k$ their effective actions differ by a local functional $\Delta$ of dimension at most four with $s\Delta=0$, where $s$ is the BRST operator. By the theorem on local BRST cohomology \cite{BBH}, $\Delta$ is the sum of three terms:
\begin{itemize}
\item an $s$-exact term, which is a redefinition of fields or a change of the gauge fixing;
\item the integral of a gauge-invariant local density;
\item a term $\int B_\mu j^\mu+\dots$ for a conserved current $j$, which can arise because $G$ has an abelian factor. It changes the charges of the fields. For generic Yukawa matrices $j$ is a combination of the currents of the baryon number and of the lepton numbers (the three lepton numbers of the generations without $\nu^c$, the total lepton number with $\nu^c$ and $M=0$; for generic $M\ne0$ the lepton numbers are not conserved).
\end{itemize}
The third term is excluded because the representation of $G$ on the fields is fixed. In the quantized theory this condition is the Ward identity of $\U(1)$ with the prescribed charges. It is consistent with the fact that a representation of a compact group has no continuous deformations.

\emph{Step 3: enumeration.} The invariant densities of dimension at most four are given by Lemma~\ref{lem:terms}; topological terms do not contribute in perturbation theory. Changes of the kinetic terms of matter are removed by linear field redefinitions, and those of the gauge fields are changes of $g_i$. The remaining terms are changes of $c$, $t$ and $M$. The same argument applies to the divergent parts. Induction on $k$ gives (1) and (2). (3) follows by comparison with \eqref{L0}.
\end{proof}

We use the following definition from \cite{I}.

\begin{definition}\label{def:min}
A \emph{renormalizable quantization} of a classical gauge theory consists of a set $A$ of added left-handed fermions such that all gauge, mixed gravitational and Witten anomalies cancel, together with all gauge-invariant local terms of dimension at most four in the resulting fields, with arbitrary coefficients. It is \emph{minimal} if no nonzero subrepresentation of $A$ is anomaly-free by itself.
\end{definition}

For the theory \eqref{L0} the anomalies cancel. So every admissible $A$ is anomaly-free, and a minimal $A$ is zero. Hence in a minimal renormalizable quantization no fields are added, and its Lagrangian is \eqref{Lq}. This is not a single theory but a family of theories: besides the parameters \eqref{couplings} of the conformal theory it contains the new parameters $t$ and $M$.

\begin{corollary}\label{cor:sm}
The minimal renormalizable quantization of the conformal theory \eqref{L0} is
\begin{itemize}
\item without $\nu^c$: \textbf{the Standard Model}, with massless neutrinos;
\item with $\nu^c$: \textbf{the Standard Model with massive neutrinos}. For $M=0$ these are Dirac masses. For $M\ne0$ they are Majorana masses, small if $M$ is large (seesaw).
\end{itemize}
\end{corollary}

\textbf{The role of the classical limit.} There are two ways to understand \eqref{Lq}.
\begin{itemize}
\item \emph{As a quantization in the strict sense.} The limit $\hbar\to0$ is the conformal theory. Then $t$ and $M$ are formal series in $\hbar$ without constant term. They are finite renormalizations that are allowed because dimensional parameters are not forbidden by gauge invariance.
\item \emph{As a deformation.} $t$ and $M$ are of order $\hbar^0$. This is the usual perturbation theory for the Standard Model.
\end{itemize}
At the level of the classical action the two are related by a dilation. For $\rho>0$ let $\Phi_\rho(x)=\rho^{d}\Phi(\rho x)$ for a field of dimension $d$. Then
\begin{equation}\label{dil}
S(c,\rho^2t,\rho M)[\Phi_\rho]=S(c,t,M)[\Phi].
\end{equation}
With $\rho^2=\hbar$ this turns $t$ of order $1$ into $t$ of order $\hbar$, and $M$ of order $1$ into $M$ of order $\hbar^{1/2}$. (If one wants integer powers of $\hbar$ for both parameters, one can take $\rho=\hbar$; then $t$ is of order $\hbar^2$ and $M$ of order $\hbar$.) In the quantum theory the normalization scale $\mu$ should be multiplied by $\rho$ as well. So a small mass parameter in the first sense describes the usual theory at correspondingly small momenta.

\textbf{The choice $t=0$, $M=0$} is consistent. In a mass-independent scheme $t$ and $M$ are renormalized multiplicatively, apart from terms $M\bar M$ in $t$. If they vanish at one scale, they vanish at all scales. But then the observed masses are not reproduced: with the measured top quark mass, radiative corrections do not produce the observed symmetry breaking by the mechanism of \cite{CW} in perturbation theory.

\subsection{Violation of conformal invariance}

The couplings $c$ depend on the scale $\mu$. At one loop, with three generations,
\begin{equation}\label{beta}
16\pi^2\mu\frac{dg_i}{d\mu}=b_ig_i^3,\qquad (b_3,b_2,b_Y)=\Big(-7,-\frac{19}6,\frac{41}6\Big).
\end{equation}
Put
\begin{equation}\label{Tdef}
\begin{aligned}
\mathcal T&=\Tr\big(3Y_uY_u^\dagger+3Y_dY_d^\dagger+Y_eY_e^\dagger+Y_\nu Y_\nu^\dagger\big),\\
\mathcal T_4&=\Tr\big(3(Y_uY_u^\dagger)^2+3(Y_dY_d^\dagger)^2+(Y_eY_e^\dagger)^2+(Y_\nu Y_\nu^\dagger)^2\big).
\end{aligned}
\end{equation}
Then
\begin{align}
16\pi^2\mu\frac{d\lambda}{d\mu}&=24\lambda^2+\lambda\big(4\mathcal T-9g_2^2-3g_Y^2\big)-2\mathcal T_4+\tfrac38\big(2g_2^4+(g_2^2+g_Y^2)^2\big),\label{blambda}\\
\mu\frac{dt}{d\mu}&=\gamma\,t,\qquad \gamma=\frac1{16\pi^2}\Big(12\lambda+2\mathcal T-\tfrac92g_2^2-\tfrac32g_Y^2\Big)\qquad(M=0).\label{gammat}
\end{align}
The one-loop equations have no fixed point with nonzero couplings: all $b_i$ are different from zero, so the gauge couplings must vanish at a fixed point, and then the one-loop equations for the Yukawa couplings and \eqref{blambda} show that the Yukawa couplings and $\lambda$ vanish too. So there is no conformal point at small nonzero couplings. In the classical theory \eqref{Lq} with $M=0$ the trace of the tensor \eqref{stress} is $\Theta^\mu{}_\mu=-2t\,H^\dagger H$ on the field equations. In the quantum theory the trace of the stress tensor is, up to field equations and BRST-exact terms,
\begin{equation}\label{trace}
\Theta^\mu{}_\mu=\sum_a\beta^a\Big[\frac{\partial\Lag_0}{\partial c^a}\Big]-(2-\gamma)\,t\,[H^\dagger H]+(\text{terms with }M),
\end{equation}
where $\beta^a=\mu\,dc^a/d\mu$. The first sum is present even for $t=M=0$. So \emph{quantization preserves gauge invariance and breaks conformal invariance} in two ways: by the running of the couplings and by the parameters $t$ and $M$.

\section{The Standard Model}\label{sec:sm}

\subsection{Symmetry breaking and masses}

For $\lambda>0$ and $t>0$ the potential
\[
V=-t\,H^\dagger H+\lambda(H^\dagger H)^2=\lambda\Big(H^\dagger H-\frac{v^2}2\Big)^2+\text{const},\qquad v^2=\frac t\lambda,
\]
has the minimum $H^\dagger H=v^2/2$. Choose $H_0=(0,v/\sqrt2)$. The unbroken Lie algebra is $\su(3)\oplus\uu(1)$, where the abelian part is generated by the electric charge $T_3+Y$. With $H=(0,(v+h)/\sqrt2)$ the masses at tree level are
\begin{equation}\label{masses}
m_h^2=2t,\qquad m_W^2=\frac{g_2^2v^2}4,\qquad m_Z^2=\frac{(g_2^2+g_Y^2)v^2}4,\qquad M_f=\frac{v}{\sqrt2}\,Y_f\quad(f=u,d,e).
\end{equation}
The photon and the gluons are massless. For $t\le0$ and $\lambda>0$ the symmetry is not broken at tree level (for $t<0$ the scalar field has the mass squared $-t$ and the other fields are massless). So the sign of $t$ decides whether the symmetry is broken and the masses \eqref{masses} appear.

\subsection{Neutrino masses}

Put $m_D=vY_\nu/\sqrt2$.
\begin{itemize}
\item \textbf{Without $\nu^c$} neutrinos are massless. The operator $(LH)^2$, which would give them a mass, has dimension five and is not renormalizable.
\item \textbf{With $\nu^c$ and $M=0$} neutrinos have Dirac masses $m_D$. Lepton number is conserved in perturbation theory. Setting $M=0$ is consistent because it increases the symmetry.
\item \textbf{With $\nu^c$ and $M\gg m_D$} ($M$ is invertible and $m_DM^{-1}$ is small) the light neutrinos have in the leading order the Majorana mass matrix $-m_DM^{-1}m_D^{T}$, up to phase conventions.
\end{itemize}

\subsection{The parameters}

\begin{proposition}
For generic couplings the numbers of physical parameters are the following. The angle $\bar\theta$ of the strong interaction, which does not affect the classical field equations, is not included.
\begin{center}
\normalfont\small
\begin{tabular}{@{}lccc@{}}
\toprule
Quantized theory & In the conformal theory & Added by quantization & Total\\
\midrule
Standard Model & $17$ & $1$ \ ($t$) & $18$\\
Dirac neutrinos, $M=0$ & $24$ & $1$ \ ($t$) & $25$\\
Majorana neutrinos & $24$ & $12$ \ ($t$ and $M$) & $36$\\
\bottomrule
\end{tabular}
\end{center}
\end{proposition}
\begin{proof}
$g_3,g_2,g_Y,\lambda$ give $4$. The Yukawa matrices are counted modulo unitary changes of basis of the generations.
\begin{itemize}
\item Without $\nu^c$: three matrices have $54$ real entries. The group $\U(3)^5$ has dimension $45$, and a subgroup of dimension $4$ acts trivially (baryon number and three lepton numbers). This gives $54-45+4=13$.
\item With $\nu^c$ and $M=0$: $72-54+2=20$.
\item With $M$: $72+12-54+1=31$, because only baryon number acts trivially. This is $11$ more, and $t$ gives one more.\qedhere
\end{itemize}
\end{proof}

These are the numbers of parameters of the Standard Model and of its extensions. Matching to experiment is possible for all measured values (the observed neutrino oscillations require $\nu^c$), and the conformal theory does not predict them. For example, the Fermi constant $G_F$ and the mass $m_h=125.1$ GeV give at tree level
\begin{equation}\label{match}
v=(\sqrt2\,G_F)^{-1/2}=246.2\ \text{GeV},\qquad \lambda=\frac{m_h^2}{2v^2}=0.129,\qquad \sqrt t=\frac{m_h}{\sqrt2}=88.5\ \text{GeV}.
\end{equation}
So the only dimensional parameter added to the conformal theory in the case of the Standard Model is $\sqrt t\approx88$ GeV.

\section{Operator product expansions}\label{sec:ope}

The operator product expansion (OPE) shows in another way what quantization changes. In this section we use Euclidean conventions. Formulas for spinors are given up to phase conventions. Let $G(x)=1/4\pi^2x^2$, $\slashed x=x_\mu\sigma^\mu$ and $O=H^\dagger H$.

\subsection{The conformal theory}

At zero coupling the theory is a free conformal quantum theory, with
\begin{equation}\label{free}
H_i(x)\bar H^j(0)\sim\delta_i^jG(x),\qquad \psi(x)\bar\psi(0)\sim\frac{\slashed x}{2\pi^2x^4},\qquad O(x)O(0)\sim2G(x)^2+2G(x)O(0)+\dots
\end{equation}
To first order in the couplings the correlation functions considered below remain conformally covariant at separated points. (Composite operators can have anomalous dimensions already in this order; for $O$ see \eqref{gammat}.)
\begin{itemize}
\item \textbf{Currents.} If $J^A_\mu$ is the matter current of the generator $A$, acting on fields by $\rho(A)$, then
\begin{equation}\label{JPhi}
J^A_\mu(x)\Phi(0)\sim\frac{x_\mu}{2\pi^2x^4}\,\rho(A)\Phi(0).
\end{equation}
Here the current is normalized in such a way that its flux through a small sphere around the origin acts on $\Phi(0)$ by $\rho(A)$. For spinors there is an additional spin structure of the same degree with zero flux.
\item \textbf{Fermions.} To first order in the Yukawa couplings
\begin{equation}\label{pp}
\begin{aligned}
Q_\alpha(x)u^c_\beta(0)&\sim\epsilon_{\alpha\beta}\,G(x)\,\overline{Y_u}\,\bar H(0), & Q_\alpha(x)d^c_\beta(0)&\sim\epsilon_{\alpha\beta}\,G(x)\,\overline{Y_d}\,\bar{\Ht}(0),\\
L_\alpha(x)e^c_\beta(0)&\sim\epsilon_{\alpha\beta}\,G(x)\,\overline{Y_e}\,\bar{\Ht}(0), & L_\alpha(x)\nu^c_\beta(0)&\sim\epsilon_{\alpha\beta}\,G(x)\,\overline{Y_\nu}\,\bar H(0),
\end{aligned}
\end{equation}
where $\alpha,\beta$ are the spinor indices.
\end{itemize}

\begin{proof}[Proof of \eqref{pp}]
The three-point function of two fermions and a scalar contains one vertex. Its integral over the position of the vertex is given by the star--triangle identity
\begin{equation}\label{star}
\int d^4w\,\frac{(\slashed x_1-\slashed w)(\slashed{\bar w}-\slashed{\bar x}_2)}{|x_1-w|^4|w-x_2|^4|x_3-w|^2}=\pi^2\,\frac{\slashed x_{13}\,\slashed{\bar x}_{32}}{x_{12}^2\,x_{13}^2\,x_{23}^2},
\end{equation}
which holds because the dimensions $\frac32,\frac32,1$ at the vertex add up to $4$. With the propagators \eqref{free} the three-point function has the coefficient $\overline Y/16\pi^4$. As $x_1\to x_2$ it becomes $\epsilon_{\alpha\beta}\,\overline Y\,G(x_{12})G(x_{23})$, up to a phase. This is \eqref{pp}.
\end{proof}

So the first-order OPE contains the data of the classical theory: the representation of $G$ is seen in \eqref{JPhi}, and the Yukawa matrices are seen in \eqref{pp}. In the same way the constant $\lambda$ is seen in the four-point function of the scalar field.

\subsection{The quantized theory}

For the quantized theory we assume the OPE to all orders in perturbation theory. For Yang--Mills theory without matter it is proved in \cite{FH}. The following changes occur.
\begin{itemize}
\item \textbf{Logarithms.} The coefficients satisfy the renormalization group equation. For $t=M=0$, if the operators do not mix, the coefficient of $C$ in the product of $A$ and $B$ is
\begin{equation}\label{lead}
\mathcal C_{AB}^{\,C}(x)=\frac{\widehat{\mathcal C}\big(\bar c(1/|x|)\big)}{|x|^{d_A+d_B-d_C}}\,\exp\int_\mu^{1/|x|}(\gamma_A+\gamma_B-\gamma_C)\,\frac{d\mu'}{\mu'},
\end{equation}
where $\bar c$ are the running couplings and $\gamma_A$ the anomalous dimensions. For $O$ the anomalous dimension is $\gamma$ of \eqref{gammat}. With the measured couplings it is about $0.03$ at the scale $m_Z$.
\item \textbf{Mass terms.} In a mass-independent renormalization scheme the coefficients depend polynomially on $t$ and $M$ at each order; the dependence on the masses that is not polynomial is contained in the expectation values of the operators. In lowest order
\begin{equation}\label{mt}
H_i(x)\bar H^j(0)\sim\delta_i^j\Big(\frac1{4\pi^2x^2}-\frac{t}{16\pi^2}\log\mu^2x^2\Big),\qquad \nu^c_\alpha(x)\nu^c_\beta(0)\sim\epsilon_{\alpha\beta}\,\frac{\overline M}{4\pi^2x^2}.
\end{equation}
These terms are less singular than the leading ones by $|x|^2$ and $|x|$. At short distances the products approach those of the massless theory, up to logarithms.
\item \textbf{Expectation values.} After symmetry breaking the coefficients are unchanged, but operators have nonzero expectation values, such as $\langle O\rangle=v^2/2$ at tree level. Then \eqref{pp} gives in the unitary gauge, for the component $u_L$ of $Q$ that is selected by $H_0$,
\begin{equation}\label{vev}
\langle u_{L\alpha}(x)u^c_\beta(0)\rangle\sim\epsilon_{\alpha\beta}\,\frac{\overline{M_u}}{4\pi^2x^2},\qquad M_u=\frac{v}{\sqrt2}Y_u,
\end{equation}
in agreement with the expansion of the massive propagator.
\end{itemize}
For the hypercharge current the relation \eqref{JPhi} is protected by the Ward identity and does not change. (The matter currents of the nonabelian factors are only covariantly conserved; for them the Ward identity holds for the conserved current of the gauge-fixed theory, which contains also the gauge fields and the ghosts.) The products are the same as in the conformal theory. Only their coefficients are modified.

\section{L-functionals and the limit \texorpdfstring{$\hbar\to0$}{hbar -> 0}}\label{sec:L}

In the quantized theory the photon is massless. So for charged particles the scattering matrix in Fock space is not defined, and only inclusive cross sections have a direct physical meaning. A formalism that is appropriate in this situation is the formalism of L-functionals \cite{S67,Sbook,Sadiab,SL}. In this section we recall the definition of L-functional, formulate it for the gauge theory \eqref{Lq} by means of the BRST formalism, and notice that the equations of this formalism and the evolution operator have a limit as $\hbar\to0$.

In this section we do not set $\hbar=1$. The considerations are formal: we work in perturbation theory and do not discuss infrared problems. For quantum electrodynamics these problems are studied in the formalism of L-functionals in \cite{FS}.

\subsection{The definition}

Consider operators $\hat a(k),\hat a^+(k)$ that obey the canonical commutation relations (CCR)
\begin{equation}\label{ccr}
[\hat a(k),\hat a^+(k')]=\hbar\,\delta(k,k'),\qquad[\hat a(k),\hat a(k')]=[\hat a^+(k),\hat a^+(k')]=0 ,
\end{equation}
where $k$ runs over a measure space (momenta and discrete indices). To a density matrix $K$ in any representation of CCR one assigns the \emph{L-functional}
\begin{equation}\label{Ldef}
L_K(\alpha^*,\alpha)=\Tr\Big(e^{-\hat a^+(\alpha)}e^{\hat a(\alpha^*)}K\Big).
\end{equation}
Here $\alpha(k)$ is a square-integrable function and
\[
\hat a^+(\alpha)=\int\alpha(k)\hat a^+(k)\,dk,\qquad\hat a(\alpha^*)=\int\alpha^*(k)\hat a(k)\,dk .
\]
The functional is well defined, because the operator $e^{-\hat a^+(\alpha)}e^{\hat a(\alpha^*)}$ is a unitary operator multiplied by a number.

Equivalently, $L_K$ is the linear functional $A\mapsto\Tr(AK)$ on the Weyl algebra $\mathcal W_\hbar$ generated by operators that obey \eqref{ccr}; in \eqref{Ldef} it is written in terms of its values on the elements $e^{-\hat a^+(\alpha)}e^{\hat a(\alpha^*)}$. In this way the states in all representations of CCR are described at the same time, and Hilbert spaces are not needed. For operators that obey the canonical anticommutation relations (CAR) with $\hbar$ on the right-hand side the definition is the same, with anticommuting $\alpha$.

Every element $\hat A$ of the Weyl algebra gives two operators $A$ and $\widetilde A$ in the space $\mathcal L$ of L-functionals:
\begin{equation}\label{leftright}
\widetilde AL_K=L_{\hat AK},\qquad AL_K=L_{K\hat A^*} .
\end{equation}
They correspond to the multiplication of the density matrix from the left and from the right. Operators of the first kind commute with operators of the second kind. For the generators it follows from \eqref{ccr} that
\begin{equation}\label{aops}
\begin{aligned}
\tilde a(k)&=\frac{\delta}{\delta\alpha^*(k)}, &\qquad \tilde a^+(k)&=\hbar\,\alpha^*(k)-\frac{\delta}{\delta\alpha(k)},\\
a(k)&=-\frac{\delta}{\delta\alpha(k)}, &\qquad a^+(k)&=\frac{\delta}{\delta\alpha^*(k)}-\hbar\,\alpha(k) .
\end{aligned}
\end{equation}
If $\hat H$ is the Hamiltonian, the equation $i\hbar\,dK/d\tau=[\hat H,K]$ for the dependence on the time $\tau$ gives the equation of motion for L-functionals:
\begin{equation}\label{Leq}
i\hbar\,\frac{dL}{d\tau}=\mathcal HL,\qquad\mathcal H=\widetilde H-H .
\end{equation}
Here $\hat H$ can be a formal expression that does not define an operator in Fock space, while $\mathcal H$ is an operator in $\mathcal L$.

\subsection{The BRST formalism}

For the gauge theory \eqref{Lq} the definition requires a choice of gauge. In quantum electrodynamics one can use the Coulomb gauge \cite{FS}. For the group $\SU(3)\times\U(2)$ it is more convenient to use the BRST formalism \cite{BRS,Tyutin,KO}.

Add to the fields the ghost $\omega$, the antighost $\bar\omega$ and the auxiliary field $b$, all with values in the Lie algebra of $G$. The BRST transformation is the odd derivation $s$ with
\begin{equation}\label{brst}
sA_\mu=D_\mu\omega,\qquad s\Phi=i\rho(\omega)\Phi,\qquad s\omega=\tfrac i2[\omega,\omega],\qquad s\bar\omega=b,\qquad sb=0 .
\end{equation}
Here $A_\mu$ stands for all gauge fields, normalized in such a way that the coupling constants are included in them, $\Phi$ stands for the fields $\psi$ and $H$, and $\rho$ is the representation of the Lie algebra on these fields. One has $s^2=0$. The Lagrangian \eqref{Lq} is replaced by
\begin{equation}\label{gf}
\Lag_{\mathrm{gf}}=\Lag+s\Psi,\qquad\text{for example}\quad\Psi=\sum_a\bar\omega^{a}\big(\partial^\mu A^a_\mu+\tfrac\xi2\,b^a\big).
\end{equation}
Canonical quantization of $\Lag_{\mathrm{gf}}$ gives creation and annihilation operators for all fields, including the unphysical polarizations of the gauge fields and the ghosts. They obey CCR and CAR with $\hbar$ on the right-hand side and act in a space with an indefinite Hermitian form. Let $\mathcal W_\hbar$ now denote the algebra generated by these operators. It is graded by the ghost number. The BRST charge $\hat Q$ satisfies $\hat Q^2=0$, $\hat Q^*=\hat Q$ and $[\hat Q,\hat H]=0$. It defines a differential in $\mathcal W_\hbar$, which we denote again by $s$:
\begin{equation}\label{sdef}
sA=\frac i\hbar\,[\hat Q,A\},
\end{equation}
where $[\ ,\ \}$ is the graded commutator. The observables are the elements $A$ of ghost number zero with $sA=0$, considered up to elements of the form $sB$ \cite{KO}.

\begin{definition}\label{def:L}
An \emph{L-functional} of the gauge theory is a linear functional $L$ on $\mathcal W_\hbar$. It is represented by a function of the form \eqref{Ldef} of sources for all creation and annihilation operators; the sources commute for bosons and anticommute for fermions and ghosts. An L-functional is \emph{physical} if
\begin{equation}\label{closed}
L(sA)=0\quad\text{for all }A\in\mathcal W_\hbar
\end{equation}
and $L(A^*A)\ge0$ for all $A$ of ghost number zero with $sA=0$. Two physical L-functionals are \emph{equivalent} if they coincide on all $A$ of ghost number zero with $sA=0$.
\end{definition}

For example, under the assumptions of \cite{KO} a vector $\Psi$ with $\hat Q\Psi=0$ gives the physical L-functional $L(A)=\langle\Psi,A\Psi\rangle$, and the vectors $\Psi$ and $\Psi+\hat Q\chi$ give equivalent L-functionals.

Write the condition \eqref{closed} as $\mathcal QL=0$, where $(\mathcal QL)(A)=L(sA)$. By \eqref{leftright} the operator $\mathcal Q$ is, up to the factor $i/\hbar$ and the signs prescribed by the grading, the difference of the operators of multiplication by $\hat Q$ from the left and from the right. In the same way $\mathcal H$ in \eqref{Leq} is such a difference for $\hat H$. One has $\mathcal Q^2=0$ and $[\mathcal Q,\mathcal H]=0$. So the equation of motion \eqref{Leq} preserves the set of physical L-functionals and their equivalence. (The positivity is preserved because the evolution is induced by a $*$-automorphism of $\mathcal W_\hbar$ that commutes with $s$ and preserves the ghost number.)

\subsection{The inclusive scattering matrix}

Let $\hat H=\hat H_0+\hat V$, where $\hat H_0$ is quadratic. In the interaction representation the evolution operator $S(\tau,\tau_0)$ in the space of L-functionals obeys
\begin{equation}\label{Sint}
i\hbar\,\frac{\partial S(\tau,\tau_0)}{\partial\tau}=\mathcal V_I(\tau)\,S(\tau,\tau_0),\qquad\mathcal V=\widetilde V-V .
\end{equation}
The \emph{inclusive scattering matrix} $\mathcal S$  can be defined in terms of the adiabatic scattering matrix $S_a(+\infty,-\infty)$ \cite{Sadiab}. If the usual scattering matrix $\hat S$ exists, then $\mathcal SL_K=L_{\hat SK\hat S^*}$, and by \eqref{leftright}
\begin{equation}\label{inclcs}
\big\langle1\big|\,\tilde a(p_1)a(p_1)\cdots\tilde a(p_n)a(p_n)\,\mathcal S\,\big|L_K\big\rangle
=\Tr\Big(\hat a^+(p_1)\cdots\hat a^+(p_n)\,\hat a(p_n)\cdots\hat a(p_1)\,\hat SK\hat S^*\Big),
\end{equation}
where $\langle1|L\rangle=L(1)$ is the value of $L$ at zero sources. Up to the factor $\hbar^n$ the right-hand side is the density of the probability to find in the final state particles with momenta $p_1,\dots,p_n$ and arbitrary other particles. So inclusive cross sections are matrix elements of $\mathcal S$; this explains the name.

The inclusive scattering matrix can also be expressed in terms of generalized Green functions
\[
\langle1|\,T\big(A_1(x_1,\tau_1)\cdots A_m(x_m,\tau_m)\,\widetilde B_1(x_1',\tau_1')\cdots\widetilde B_l(x_l',\tau_l')\big)\,|L\rangle
\]
on shell \cite{Sadiab,SL}. These functions appear also in the Keldysh formalism \cite{Keldysh}. This definition can be used when $\hat S$ does not exist. In the BRST formalism the operator $S(\tau,\tau_0)$ intertwines the operators $\mathcal Q$ taken in the interaction representation at the times $\tau_0$ and $\tau$. Formally this implies that $\mathcal S$ commutes with the operator $\mathcal Q$ constructed from the BRST charge of the free (asymptotic) fields \cite{KO}. So it transforms physical L-functionals into physical ones and respects their equivalence.

\subsection{The limit \texorpdfstring{$\hbar\to0$}{hbar -> 0}}

Let $a_1(k)=\delta/\delta\alpha^*(k)$ and $a_2(k)=\delta/\delta\alpha(k)$, and let $a_1^+(k)$, $a_2^+(k)$ be the operators of multiplication by $\alpha^*(k)$, $\alpha(k)$. These operators do not depend on $\hbar$, and \eqref{aops} takes the form
\begin{equation}\label{aops2}
\tilde a=a_1,\qquad\tilde a^+=\hbar\,a_1^+-a_2,\qquad a=-a_2,\qquad a^+=a_1-\hbar\,a_2^+ .
\end{equation}
For $\hbar=0$ we obtain $\tilde a=a^+$ and $\tilde a^+=a$: the multiplications from the left and from the right coincide.

\begin{proposition}\label{prop:hbar}
Let $\hat H$ and $\hat Q$ be polynomials in the creation and annihilation operators with coefficients that are formal series in $\hbar$ (for example, do not depend on $\hbar$). Then the operators $\hbar^{-1}\mathcal H$ and $\mathcal Q$, written in terms of $a_i$, $a_i^+$, are formal series in $\hbar$. Hence
\begin{enumerate}
\item the equation of motion $i\,dL/d\tau=\hbar^{-1}\mathcal HL$ and the condition $\mathcal QL=0$ have a limit as $\hbar\to0$;
\item in every order of perturbation theory the operator $S(\tau,\tau_0)$ with finite $\tau$, $\tau_0$ has a limit as $\hbar\to0$.
\end{enumerate}
\end{proposition}
\begin{proof}
By \eqref{aops2} the operators $\widetilde H$ and $H$ are formal series in $\hbar$ that coincide for $\hbar=0$. So $\mathcal H=\widetilde H-H$ is divisible by $\hbar$. The same is true for $\hat Q$ and for $\hat V$; for fermions the formulas are similar. By \eqref{Sint} the perturbation series for $S(\tau,\tau_0)$ is a series in $\hbar^{-1}\mathcal V_I$.
\end{proof}

In contrast, the perturbation series for the usual evolution operator and for the usual scattering matrix $\hat S$ are series in $\hbar^{-1}\hat V_I$, and in an interacting theory these operators in general have no limit as $\hbar\to0$.

The limit has a simple meaning. For $\hbar\to0$ the algebra $\mathcal W_\hbar$ becomes the algebra $\mathcal W_0$ of functions of the classical variables $z(k)$, $\bar z(k)$ that correspond to $\hat a(k)$, $\hat a^+(k)$ (anticommuting variables for fermions and ghosts), and $\frac i\hbar[\ ,\ \}$ becomes a Poisson bracket. An L-functional becomes a linear functional on $\mathcal W_0$, for example (for bosonic variables)
\begin{equation}\label{classL}
L(\alpha^*,\alpha)=\int e^{\,\alpha^*(z)-\alpha(\bar z)}\,d\mu,\qquad\alpha^*(z)=\int\alpha^*(k)z(k)\,dk,\quad\alpha(\bar z)=\int\alpha(k)\bar z(k)\,dk ,
\end{equation}
where $\mu$ is a probability distribution on the classical phase space. So L-functionals describe quantum states and classical states in the same way.
\begin{itemize}
\item The equation of motion becomes the Liouville equation for $\mu$ with the classical Hamiltonian.
\item The differential \eqref{sdef} becomes the classical BRST differential, the Poisson bracket with the classical BRST charge \cite{HT}. The condition \eqref{closed} keeps its form.
\item The evolution operator in the space of L-functionals becomes the transformation of the distributions $\mu$ that is induced by evolution governed by the Liouville equation. In terms of diagrams, only tree diagrams remain in the evolution operator. So the evolution operator has no ultraviolet divergences in the limit, and the counterterms, which are of order $\hbar$, do not contribute. (Ultraviolet divergences can still appear when one calculates the expectation values in a state that is not concentrated on smooth fields, for example, in an equilibrium state of the classical field; this is the ultraviolet catastrophe of classical statistical physics.)
\end{itemize}

For the theory \eqref{Lq} the operators $\hat H$ and $\hat Q$ are obtained from $\Lag_{\mathrm{gf}}$. As was explained in Section~\ref{sec:q}, there are two ways to understand the parameters $t$ and $M$.
\begin{itemize}
\item If $t$ and $M$ are series in $\hbar$ without a constant term, they do not contribute to the limit. (We do not shift the field $H$ by its expectation value, which in this case is of order $\hbar^{1/2}$.) Then the limit as $\hbar\to0$ of the equation of motion for L-functionals is determined by the classical conformal theory \eqref{L0}. So in the formalism of L-functionals the conformal theory is the limit of the Standard Model as $\hbar\to0$ not only at the level of actions, but also at the level of dynamics.
\item If $t$ and $M$ are of order $\hbar^0$, the limit is determined by the classical field theory with the Lagrangian \eqref{Lq}.
\end{itemize}
In a theory with massless fields, the inclusive scattering matrix does not necessarily exist (for example, in QED the inclusive cross sections are finite, but in general the matrix elements of the inclusive scattering matrix diverge). 

The natural question in the Standard Model can be formulated as follows.  Let us fix the state $\omega$ represented by a physical L-functional $\underline\omega$ at the time $\tau=0$. We are interested in the state obtained from $\omega$
by evolution; we can calculate the corresponding L-functional by applying the perturbation theory  to  $S(\tau,0)$. Let us assume that a detector $A$ (interpreted as a BRST-closed observable) measures $S(\tau,0)\underline \omega$ at the moment $\tau$.  We should find a family of detectors $A(\tau)$ in such a way that the result of the measurement has a finite limit as $\tau\to +\infty$ (in this case we say that the family $A(\tau)$ is an asymptotic observable).
In Section~\ref{sec:asym} we solve a similar problem in the classical limit in terms of CFT; this is an essential step in the solution of the problem in the Standard Model, which is also discussed there.

\section{Asymptotic observables}\label{sec:asym}

\subsection{The problem}

Let $\underline\omega$ be a physical L-functional that represents a state at the time $\tau=0$, and let $\underline\omega_\tau$ be the L-functional that is obtained from it by evolution during the time $\tau$. We say that a family $A(\tau)$ of BRST-closed observables (detectors) is an \emph{asymptotic observable} for a class of states if the limit
\begin{equation}\label{asdef}
\lim_{\tau\to+\infty}\underline\omega_\tau\big(A(\tau)\big)
\end{equation}
exists for all states of this class. The problem formulated at the end of Section~\ref{sec:L} is to find such families. In Section~\ref{sec:asymcl} we solve this problem in the classical conformal theory: we construct asymptotic observables that are integrals of local gauge-invariant fields over the space. Their limits are functions of the radiation fields; the simplest of them measure the flow of energy. In Section~\ref{sec:asymq} we describe the corresponding detectors in the Standard Model.

\subsection{The classical conformal theory}\label{sec:asymcl}

In the limit $\hbar\to0$ a state is a probability distribution $\mu$ on the space of initial data $z$ of the classical field equations, an observable is a gauge-invariant function $A$ of the data, and
\begin{equation}\label{clev}
\underline\omega_\tau(A)=\int A(\Phi_\tau z)\,d\mu(z),
\end{equation}
where $\Phi_\tau z$ denotes the data at the time $\tau$ of the solution with the data $z$ at the time $0$ (Section~\ref{sec:L}). The classical variables that correspond to the spinor fields are anticommuting. So the spinor fields in the classical field equations should be considered as fields with values in the odd part of a Grassmann algebra (and the bosonic fields as fields with values in its even part), and the integral over the corresponding variables in \eqref{clev} is understood in the sense of Berezin. The statements below are valid for such fields (the terms of positive degree in the expansion of a solution in the generators of the Grassmann algebra satisfy linear hyperbolic equations), and also for spinor fields with commuting components, which are considered in \cite{CC}. So we have to find functions $A(\tau)$ such that $A(\tau)(\Phi_\tau z)$ has a limit as $\tau\to+\infty$. For this we need the behaviour of the solutions of the field equations of the theory \eqref{L0} at large times. We obtain it from conformal invariance.

Let $x=(x^0,\mathbf x)$ and $x^2=(x^0)^2-\mathbf x^2$. Let $V^+$ and $V^-$ be the interiors of the future and of the past light cone of the origin. Consider the transformation
\begin{equation}\label{Kdef}
\mathcal K(x)=\frac{(-x^0,\mathbf x)}{x^2}.
\end{equation}

\begin{lemma}\label{lem:K}
\begin{enumerate}
\item $\mathcal K$ is an involution that maps $V^+$ onto $V^-$. It is conformal: it multiplies the metric by $(x^2)^{-2}$, and its matrix of derivatives at the point $x$ is $(x^2)^{-1}\Lambda(x)$, where $\Lambda(x)$ is a Lorentz boost for $x\in V^+$. It belongs to the connected component of the conformal group: it is the rotation by the angle $\pi$ generated by $\frac12(P_0+K_0)$.
\item If $(A,H,\psi)$ is a solution of the field equations of the theory \eqref{L0} in a domain $D\subset V^+$, then the fields
\begin{equation}\label{Kfields}
H'(x')=x^2H(x),\qquad\psi'(x')=x^2\,\Big(x^0+\sum_jx^j\sigma_j\Big)\,\psi(x),\qquad A'=\mathcal K^*A,
\end{equation}
where $x'=\mathcal K(x)$, form a solution in the domain $\mathcal K(D)\subset V^-$. Here $\sigma_j$ are the Pauli matrices and $A$ is considered as a $1$-form.
\item Let $u>0$, let $n$ be a unit vector, $k=(1,n)$ and $k_-=(-1,n)$. As $r\to\infty$,
\begin{equation}\label{Kscri}
\mathcal K(u+r,\,rn)=\frac{k_-}{2u}-\frac{k}{4r}+O(r^{-2}),\qquad\Lambda^\nu{}_\mu=-\frac ru\,k_-^\nu k_\mu+O(1),\qquad k_\mu=(1,-n).
\end{equation}
\end{enumerate}
\end{lemma}
\begin{proof}
The statements 1 and 3 are verified by a direct calculation. The transformation $\mathcal K$ preserves the orientation and the direction of time. So the statement 2 follows from the invariance of the action under conformal transformations (Section~\ref{sec:classical}); the matrix $x^0+\sum_jx^j\sigma_j$ is, up to the factor $(x^2)^{1/2}$, the matrix of the boost $\Lambda(x)$ in the spinor representation.
\end{proof}

By \eqref{Kscri} the transformation $\mathcal K$ maps a neighbourhood of future null infinity ($r\to\infty$ with fixed $u$) onto a neighbourhood of the past light cone $N^-$ of the origin, and the infinitely remote future is mapped to the origin. A gauge-invariant field $O_{\mu_1\dots\mu_s}$ that is conformally covariant of dimension $\Delta$ is transformed by the formula
\begin{equation}\label{Ktensor}
O_{\mu_1\dots\mu_s}(x)=(x^2)^{-\Delta}\,\Lambda^{\nu_1}{}_{\mu_1}\cdots\Lambda^{\nu_s}{}_{\mu_s}\,O'_{\nu_1\dots\nu_s}(x'),
\end{equation}
where $O'$ is the same field constructed from $A',H',\psi'$. Examples are $H^\dagger H$ with $\Delta=2$, the currents of the hypercharge and of the baryon and lepton numbers with $\Delta=3$, and the energy-momentum tensor with $\Delta=4$. In this section $T_{\mu\nu}$ denotes the improved tensor $\Theta_{\mu\nu}$ of \eqref{stress}.

\begin{theorem}\label{thm:rad}
Consider a solution of the classical field equations of the conformal theory \eqref{L0} for $\tau\ge0$ with smooth initial data at $\tau=0$ that satisfy the constraints (the Gauss law) and are such that $H$, $D_0H$, $\psi$ and the field strengths vanish for $|\mathbf x|>R$. (Then the initial data are gauge equivalent to zero for $|\mathbf x|>R$.) Let $r=|\mathbf x|$, $n=\mathbf x/r$ and $u=\tau-r$. The following statements are true in every order of perturbation theory in the coupling constants (if the constraints are satisfied in every order), and also for exact solutions if for fixed $R$ the initial data are sufficiently small in a Sobolev norm of sufficiently high order.
\begin{enumerate}
\item \emph{Radiation fields.} Let $O_{\mu_1\dots\mu_s}$ be a gauge-invariant conformally covariant symmetric tensor field of dimension $\Delta$ (a polynomial in $H$, $\psi$, the field strengths and their covariant derivatives without a constant term). As $r\to\infty$ with bounded $u$,
\begin{equation}\label{radexp}
O_{\mu_1\dots\mu_s}(\tau,\mathbf x)=\frac{1}{r^{\Delta-s}}\,\Big(k_{\mu_1}\cdots k_{\mu_s}\,O_+(u,n)+O(r^{-1})\Big),
\end{equation}
where $k_\mu=(1,-n)$ and $O(r^{-1})$ stands for a tensor with components of order $r^{-1}$; there is a complete asymptotic expansion in powers of $1/r$, without logarithms. The function $O_+$ is smooth, it vanishes for $u<-R$, and $O_+=O(u^{-\Delta-s})$ as $u\to+\infty$. For $|\mathbf x|\le(1-\varepsilon)\tau$ one has $O=O(\tau^{-2\Delta})$.
\item \emph{Detectors.} For a smooth function $f(u,n)$ with compact support put
\begin{equation}\label{det}
A_{O,f}(\tau)=\int f\Big(\tau-|\mathbf x|,\frac{\mathbf x}{|\mathbf x|}\Big)\,|\mathbf x|^{\Delta-s-2}\,O_{0\dots0}(\mathbf x)\,d^3x .
\end{equation}
The value of $A_{O,f}(\tau)$ on the solution at the time $\tau$ tends to $\int f(u,n)\,O_+(u,n)\,du\,d^2n$ as $\tau\to+\infty$.
\item \emph{Energy.} In particular, $T^{00}=r^{-2}\big(\mathcal E(u,n)+O(r^{-1})\big)$. For every bounded continuous function $h$ on $\RR^3$
\begin{equation}\label{enflow}
\lim_{\tau\to+\infty}\int h\Big(\frac{\mathbf x}\tau\Big)\,T^{00}(\tau,\mathbf x)\,d^3x=\int_{|n|=1}h(n)\,\mathcal E(n)\,d^2n,\qquad\mathcal E(n)=\int\mathcal E(u,n)\,du ,
\end{equation}
and $\int\mathcal E(n)\,d^2n$ is the energy of the solution. So all energy is radiated to null infinity.
\end{enumerate}
\end{theorem}
\begin{proof}
Fix $a>R$ and take the point with $\tau=-a$, $\mathbf x=0$ as the origin, so that $x^0=\tau+a$ and the retarded time counted from the new origin is $u+a$. The field equations have finite propagation speed. Hence for $\tau\ge0$ the fields $H$, $\psi$ and the field strengths vanish unless $u+a\ge\delta$, where $\delta=a-R>0$. So the solution is concentrated in $V^+$, and it is gauge equivalent to zero near the boundary of $V^+$.

Apply Lemma~\ref{lem:K}. We obtain a solution $(A',H',\psi')$ in the part of $V^-$ that lies in the future of the image $\Sigma'_0$ of the part $r<a$ of the initial surface. The surface $\Sigma'_0$ is the hyperboloid $x'^0=-\frac1{2a}-\big(\mathbf x'^2+\frac1{4a^2}\big)^{1/2}$. The set $x^0\ge a$, $x^0-r\ge\delta$ is mapped into the bounded set $-1/\delta\le x'^0<0$, $|\mathbf x'|\le1/(2\delta)$; outside of its image the transformed solution is gauge equivalent to zero. By \eqref{Kscri} future null infinity is mapped onto a part of the cone $N^-$.

The hyperboloid $\Sigma'_0$ is spacelike, but it is not a Cauchy surface. Let $\Sigma'$ be a smooth spacelike surface that coincides with $\Sigma'_0$ for $|\mathbf x'|\le1/(2\delta)$ and with a plane $x'^0=\mathrm{const}$ for large $|\mathbf x'|$, such that $\Sigma'$ does not lie below $\Sigma'_0$ and on $\Sigma'$ the coordinate $x'^0$ is a nonincreasing function of $|\mathbf x'|$. Then the part of $V^-$ between $\Sigma'_0$ and $\Sigma'$ lies in the domain where the transformed solution is gauge equivalent to zero. Hence the transformed data on the part $|\mathbf x'|\le1/(2\delta)$ of $\Sigma'_0$, extended by zero, are smooth data on the Cauchy surface $\Sigma'$ that satisfy the constraints and vanish outside a compact set. The past of every point of $V^-$ lies in $V^-$; therefore by the uniqueness of the solution of the Cauchy problem the solution with these data coincides, up to a gauge transformation, with $(A',H',\psi')$ in the part of $V^-$ that lies in the future of $\Sigma'$. The part $|\mathbf x'|\le1/(2\delta)$ of the cone $N^-$, which contains the image of the part $u+a\ge\delta$ of future null infinity, and the vertex of the cone lie in the future of $\Sigma'$ at a finite distance from it. In perturbation theory every order is obtained from the previous ones by solving a linear hyperbolic equation with a smooth source on a bounded interval of time. For exact solutions with small data the solution of the Cauchy problem exists and is smooth on any given bounded interval of time. Hence the gauge-invariant fields $O'$ constructed from $(A',H',\psi')$ extend to smooth fields in a neighbourhood of this part of $N^-$ and of its vertex.

Now \eqref{Ktensor} and \eqref{Kscri} give \eqref{radexp}, with
\[
O_+(u,n)=(-1)^s\,2^{-\Delta}\,(u+a)^{-\Delta-s}\,\big(k_-^{\nu_1}\cdots k_-^{\nu_s}O'_{\nu_1\dots\nu_s}\big)\Big(\frac{k_-}{2(u+a)}\Big),
\]
and the Taylor expansion of $O'$ at the points of $N^-$ gives the expansion in powers of $1/r$. The function $O_+$ vanishes for $u<-R$, because the speed of propagation is finite. Since $|\Lambda(x)|\le C(x^0)^2/x^2$ and $O'$ is bounded, we have $|O_{0\dots0}(x)|\le C(x^0)^{2s}(x^2)^{-\Delta-s}$. This gives the estimates in the statement 1. The statement 2 follows from \eqref{radexp}, because $d^3x=r^2\,dr\,d^2n$.

For $T^{00}$ the last estimate and the inequality $x^2\ge(u+a)\,x^0$ give $|T^{00}|\le C(x^0)^{-2}(u+a)^{-6}$. So the energy contained at the time $\tau$ in the region $u+a\ge U$ is less than $CU^{-5}$, uniformly in $\tau$. In the region $u+a\le U$ we use \eqref{radexp}, and there $\mathbf x/\tau\to n$. Since the energy is conserved, we obtain the statement 3 in the limit $U\to\infty$.
\end{proof}

Thus in the classical conformal theory we have constructed asymptotic observables. Consider the states $\mu$ that are concentrated on a set of initial data of the kind described in Theorem~\ref{thm:rad} (with fixed $R$) that is bounded in a Sobolev norm of sufficiently high order. For these states the families $A_{O,f}(\tau)$, the families
\begin{equation}\label{Ehcl}
E_h(\tau)=\int h\Big(\frac{\mathbf x}\tau\Big)\,T^{00}(\mathbf x)\,d^3x
\end{equation}
and all polynomials in them are asymptotic observables. By \eqref{clev} the limit \eqref{asdef} is the integral over $\mu$ of the corresponding function of the radiation fields $O_+$. The radiation fields are expressed in terms of the values on the cone $N^-$ of the fields constructed from $(A',H',\psi')$. So the limits of these asymptotic observables form an algebra of gauge-invariant functions of the data of the transformed solution on a light cone. (We do not prove that all gauge-invariant functions of these data can be obtained in this way.)

\begin{remark}\label{rem:gen}
\emph{The assumptions.} Theorem~\ref{thm:rad} and its proof do not use the gauge group and the representations. They are valid for every classical field theory in the four-dimensional Minkowski space with a Lagrangian of the form \eqref{L0}: gauge fields of a compact group, scalar fields, spinor fields, Yukawa couplings and a potential of degree four, without parameters of the dimension of mass. Only the following properties of the field equations are used: they are conformally covariant, the speed of propagation is finite, the Cauchy problem has a unique smooth solution on a bounded interval of time, and the energy is conserved. The restrictions are the following.
\begin{itemize}
\item The theory is classical. In the quantized theory the conformal invariance is violated (Section~\ref{sec:q}).
\item The fields $O$ are conformally covariant. For their derivatives the powers of $r$ in \eqref{radexp} and in \eqref{det} are different.
\item The initial data have compact support. Then the charges of the gauge group are equal to zero (Remark~\ref{rem:charge}).
\item The initial data are small, or perturbation theory is used. For the system of Yang--Mills and scalar fields without spinor fields the Cauchy problem has global solutions also for large data \cite{EM}, see also \cite{CPS,Tau}; under the conditions of these papers the restriction is not necessary. For the system with spinor fields we do not know such a result.
\end{itemize}
\end{remark}

\begin{remark}\label{rem:lit}
\emph{The literature.} The method is due to Penrose \cite{Pen}: for free massless fields the behaviour at infinity is equivalent to the regularity of the conformally transformed field. For the full system of Yang--Mills, Higgs and spinor equations the existence of global solutions for small data was proved by this method in \cite{CC}; see also \cite{Chr}. The description of scattering in terms of data on light cones was given in \cite{BSZ} for the equation $\partial_\mu\partial^\mu\phi+\lambda\phi^3=0$ and in \cite{MN} for linear fields. We do not know a paper where the statements of Theorem~\ref{thm:rad} are formulated in this form for the system \eqref{L0}; they follow from the regularity of the transformed fields on the cone $N^-$, as explained in the proof. For quantum conformal theories the detectors that measure the flow of energy were considered in \cite{HM}; their products are studied in \cite{KKSZ}.
\end{remark}

\begin{remark}\label{rem:charge}
The initial data in Theorem~\ref{thm:rad} have zero charges of the gauge group (the fluxes of the electric field strengths through a large sphere), because the field strengths vanish outside a ball; the baryon and lepton numbers are not necessarily equal to zero. For data that decrease at infinity but do not have compact support one should use, instead of $\mathcal K$, the conformal embedding of the Minkowski space in the Einstein cylinder, as in \cite{CC}. We do not consider here the states with a nonzero charge of the gauge group. For such states the radiation fields of the charged fields do not exist in the sense of \eqref{radexp}: for the electromagnetic field interacting with a massless charged scalar field $\phi$, in the Lorenz gauge the limit exists for $r\,e^{i\gamma q\log r}\phi$, where $q$ is the charge and $\gamma$ is a numerical constant, and not for $r\phi$ \cite{CKL}.
\end{remark}

\begin{remark}\label{rem:ir}
\emph{The infrared problem in the classical theory.} The radiation fields are related to the classical variables $z(\mathbf k)$ of \eqref{classL} for the outgoing fields. For a free massless scalar field $\phi$ one has $r\phi\to\phi_+(u,n)$ and
\[
z_{\rm out}(\kappa n)=\frac{i}{\sqrt{\pi\kappa}}\int e^{i\kappa u}\,\phi_+(u,n)\,du,\qquad\kappa>0 ,
\]
if the variables $z(\mathbf k)$ are normalized by the formula $\phi(\tau,\mathbf x)=(2\pi)^{-3/2}\int\big(z(\mathbf k)e^{-i|\mathbf k|\tau+i\mathbf k\mathbf x}+\bar z(\mathbf k)e^{i|\mathbf k|\tau-i\mathbf k\mathbf x}\big)(2|\mathbf k|)^{-1/2}\,d^3k$. The same formula holds for the transverse components of the gauge field in a gauge in which $rA_\perp\to C(u,n)$. In general $C(+\infty,n)\ne C(-\infty,n)$. This is the memory effect \cite{BG}; it appears because massless charged fields carry charge to null infinity. Then $z_{\rm out}(\kappa n)$ behaves as $\kappa^{-3/2}$ for $\kappa\to0$. So $\int|z_{\rm out}|^2d^3k$ diverges logarithmically, while the energy $\int|\mathbf k|\,|z_{\rm out}|^2d^3k$ is finite. This is the classical form of the infrared problem: the functions that count quanta are not asymptotic observables, and the functions that measure the flow of energy are.
\end{remark}

\subsection{The Standard Model}\label{sec:asymq}

Theorem~\ref{thm:rad} and Remark~\ref{rem:ir} suggest which detectors should be used in the quantum theory \eqref{Lq}. Let $T^{00}(\mathbf x)$ be the density of energy (renormalized, with the vacuum expectation value subtracted). It is a BRST-closed observable: the energy-momentum tensor of $\Lag_{\mathrm{gf}}$ differs from the gauge-invariant one by a term of the form $sB$. For a smooth function $h$ define $E_h(\tau)$ by the formula \eqref{Ehcl}. It measures the energy that at the time $\tau$ is at the points $\mathbf x$ with $\mathbf x/\tau$ in the support of $h$, that is, the energy that moves with the velocities $\mathbf v=\mathbf x/\tau$ in the support of $h$.

The products of the operators $E_h(\tau)$ cannot be used as detectors. Already for a free massless scalar field in the vacuum state the expectation value of $E_h(\tau)^2$ is infinite if $h$ is not a constant: the vector $E_h(\tau)|0\rangle$ consists of pairs of particles, and for a fixed total momentum of the pair its amplitude decreases only as the inverse of the momentum of a particle. To avoid this ultraviolet problem we average over the time. Let $\chi(\tau')$ be a smooth function with compact support and $\int\chi(\tau')\,d\tau'=1$. Define the detector
\begin{equation}\label{Echi}
E_{\chi,h}(\tau)=\int\chi(\tau')\,e^{i\hat H\tau'/\hbar}\,E_h(\tau)\,e^{-i\hat H\tau'/\hbar}\,d\tau' .
\end{equation}
It is BRST-closed, because $\hat H$ commutes with $\hat Q$. Its expectation value is
\[
\underline\omega_\tau\big(E_{\chi,h}(\tau)\big)=\int\chi(\tau')\,\underline\omega_{\tau+\tau'}\big(E_h(\tau)\big)\,d\tau' ,
\]
so the energy is measured during a finite interval of time. In the same way one defines the detectors $C_{\chi,h}(\tau)$ for other local BRST-closed observables $C(\mathbf x)$ with zero vacuum expectation value, for example for the density of the electric charge.

\begin{conjecture}\label{conj:E}
In the theory \eqref{Lq} the products $E_{\chi_1,h_1}(\tau)\cdots E_{\chi_k,h_k}(\tau)$ are asymptotic observables for all physical states with bounded energy.
\end{conjecture}

We say that a state has bounded energy if it is concentrated on the part of the spectrum of the Hamiltonian that lies below some number. A condition of this kind is necessary for the products: for $h=1$ the detector $E_{\chi,h}(\tau)$ is the energy, and there exist states with a finite expectation value of the energy and an infinite expectation value of its square.

If $t$ and $M$ are series in $\hbar$ without a constant term, then in the limit $\hbar\to0$ the detector $E_{\chi,h}(\tau)$ with fixed $\tau$ becomes the average over the time of the function \eqref{Ehcl} on the phase space of the conformal theory, and by Theorem~\ref{thm:rad} it has the limit \eqref{enflow} as $\tau\to+\infty$. This is an argument in favour of the conjecture, but not a proof: here the limit $\hbar\to0$ is taken before the limit $\tau\to+\infty$.

We expect that in the formalism of L-functionals the infrared divergences of perturbation theory do not appear in the quantities $\lim_{\tau\to +\infty}\underline\omega_\tau(E_{\chi,h}(\tau))$; they do not cancel; they are absent (compare \cite{FS}).

\section{Conclusion}

The Standard Model is determined by a classical conformal field theory. This theory is the most general one without dimensional parameters for the given fields. It is free of anomalies, so quantization does not require new fields. Quantization adds the parameter $t$, whose square root is the only mass scale of the tree action. If right-handed neutrinos are included, it also adds the mass matrix $M$. The values of the parameters, the number of generations and the sign of $t$ are not explained.

The quantized theory can be described in the formalism of L-functionals, which for a gauge theory is formulated by means of the BRST formalism. In this formalism, the  evolution operator  is well-defined and has  a limit as $\hbar\to0$. If the mass parameters are of order $\hbar$, this limit is determined by the conformal theory.

In the classical conformal theory we construct asymptotic observables. Their limits are functions of the radiation fields; the simplest of them measure the flow of energy. We expect that in the Standard Model the detectors that measure the flow of energy during a finite interval of time are asymptotic observables as well.

{\bf Acknowledgments}

This paper was written by AI (Claude and ChatGPT). I formulated the problems and corrected mistakes.

\end{document}